\documentclass[%
preprint,
nofootinbib,
superscriptaddress,
 amsmath,amssymb,
 aps,pra
]{revtex4-1}
\usepackage{amsmath}
\usepackage{graphicx}
\usepackage{hyperref}
\usepackage{siunitx}
\usepackage{lineno}
\usepackage{natbib}

\setcitestyle{super}

\usepackage{graphicx}
\usepackage{dcolumn}
\usepackage{bm}
\usepackage{verbatim}   
\usepackage{color}
\usepackage[normalem]{ulem}

\begin{document}


\title{Efficient Energy Dissipation and Localization of Low-Energy Electrons via Interatomic Coulombic Electron Capture in Liquid Water}

\author{Kahina Seker}
\affiliation{
	Sorbonne Universit\'{e}, CNRS, Laboratoire de Chimie Physique Mati\`{e}re et Rayonnement, UMR 7614, F-75005 Paris, France
}
\author{Alejandro L Garc\'{\i}a-Mu\~{n}oz}
\affiliation{
	Sorbonne Universit\'{e}, CNRS, Laboratoire de Chimie Physique Mati\`{e}re et Rayonnement, UMR 7614, F-75005 Paris, France
}
\affiliation{Institute of Theoretical Physics, Faculty of Mathematics and Physics, Charles University, V Hole\v{s}ovi\v{c}k\'ach 2, 180 00 Prague, Czech Republic}

\author{Jan Senk}
\affiliation{
	Sorbonne Universit\'{e}, CNRS, Laboratoire de Chimie Physique Mati\`{e}re et Rayonnement, UMR 7614, F-75005 Paris, France
}
\affiliation{Institute of Theoretical Physics, Faculty of Mathematics and Physics, Charles University, V Hole\v{s}ovi\v{c}k\'ach 2, 180 00 Prague, Czech Republic}

\author{Nicolas Sisourat}
\email{nicolas.sisourat@sorbonne-universite.fr} 
\affiliation{
	Sorbonne Universit\'{e}, CNRS, Laboratoire de Chimie Physique Mati\`{e}re et Rayonnement, UMR 7614, F-75005 Paris, France
   }

\date{\today}
\begin{abstract}
Interatomic Coulombic Electron Capture (ICEC) is a fundamental yet largely unexplored mechanism for electron transport and energy dissipation in aqueous solutions. In this work, we investigate the role of ICEC in the deceleration and localization of low-energy electrons (LEEs) in liquid water containing lithium cations. Our results suggest that ICEC provides an efficient pathway for rapid energy loss, with dynamics strongly dependent on the initial kinetic energy of the electron and the cation concentration. Furthermore, ICEC contributes to the spatial localization of LEEs near cations, as the excess energy is preferentially transferred to solvent molecules within the first hydration shell. Our findings advance the understanding of electron transport in aqueous environments and highlight the significance of ICEC in radiation chemistry.
\end{abstract}
\maketitle

\section{Introduction}

When high-energy photons or charged particles interact with aqueous media, energy deposition occurs primarily through ionization processes, leading to the generation of low-energy electrons (LEEs). The scattering and subsequent behavior of LEEs in liquid water are of fundamental importance, with far-reaching implications across disciplines such as radiation chemistry, radiobiology, and the study of radiation-induced damage in aqueous systems (see e.g.~\cite{Abel13,Alizadeh15,Nikjoo2016,Signorell2020} and references therein).

LEEs are typically defined as electrons with kinetic energies below 100 eV~\cite{Lee2026}. Following their initial production, these secondary electrons undergo a series of inelastic scattering events, progressively losing energy until they are eventually thermalized and trapped as solvated electrons. Solvated electrons are highly reactive species and play a central role in radiation chemistry, as evidenced by the extensive body of literature spanning over six decades of research (see Ref.~\cite{Okpara2026} and references therein).

In this work, we investigate Interatomic Coulombic Electron Capture (ICEC)~\cite{gokhberg_environment_2009,gokhberg_interatomic_2010,bande_interatomic_2023} as a mechanism for electron transport in liquid water. ICEC is a process in which a LEE is captured by a cation, and the excess energy—comprising the electron’s kinetic energy and the cation’s electron affinity—is transferred to a neighboring water molecule, resulting in its ionization.

ICEC has been studied in various model systems~\cite{Pont13,Pont16,Sisourat18,Graves24,Jahr25}. However, it remains a largely unexplored pathway for electron dynamics in aqueous environments. Through the example of lithium monocation (Li$^+$) in water, a representative for the macrominerals that are essential in life~\cite{Zoro2019}, we investigate how ICEC can efficiently and rapidly decelerate LEEs, thereby influencing their transport properties. Moreover, this process may also contribute to the localization of solvated electrons in the vicinity of cations, with implications for the spatial distribution of reactive species in irradiated aqueous systems~\cite{Mozumder69,Schwarz69}.

\section{Methods and Computational details}

For mechanistic investigations of electron transport in liquid water, Monte Carlo track-structure simulations are the method of choice (see e.g.~\cite{Incerti19} and references therein).  To model ICEC in aqueous solutions, we use a similar approach developed in~\cite{SisouratPCCP2026}: we consider a system consisting of a simulation box of TIP3P water molecules~\cite{Jorgensen83}, an excess electron, and one lithium monocation. The size of the simulation box is chosen depending on the molar concentration of the cation. 

The interactions between water molecules are described by the AMBER force field \cite{Case2005}. Similarly to the water molecules, the electron and the cation are treated as classical particles, with their interactions described by a custom non-bonded force derived from: 

\begin{align}
U(r) = { - e^2 \over 4 \pi \epsilon_0 r} + A e^{-{r\over\rho}}.
\end{align}

The potential $U$ depends on the distance $r$ between the cation and the electron and incorporates a Coulombic term to account for electrostatic interaction and a repulsive term to prevent unphysical overlaps. The parameters are set to $A$ = 10.0 kJ.mol$^{-1}$ and $\rho$ = 0.01 nm. Furthermore, we employ the Lennard-Jones potential optimized in~\cite{Mama18} for the interaction between the lithium cation and the water molecules. Finally, a pseudopotential derived in~\cite{Schnitker87} is used for the electron-water interaction. This pseudopotential accounts for electrostatic and polarization effects.

 Initial positions of the water molecules and cations are generated by minimizing the potential energy of the system using the minimization routine implemented in OpenMM~\cite{Eastman2017}. The electron is placed at random within the box and its initial velocity is randomly oriented, with a magnitude corresponding to the prescribed initial kinetic energy.

Periodic boundary conditions are applied to simulate an infinite system. The Particle Mesh Ewald method is used for long-range electrostatic interactions, and a cutoff is applied for van der Waals interactions. The simulations are performed using the  Nos\'e-Hoover integrator as implemented in OpenMM~\cite{Eastman2017}. Moreover, we apply a damping force to the electron to mimic the electron energy loss due to inelastic collisions with water molecules. The stopping cross sections are taken from~\cite{Castillo21}.

The simulations are performed with the following parameters: the temperature is fixed at 300 K, the integration timestep is chosen as \SI{0.02}{\femto\second} and the non-bonded cutoff is set at \SI{1.0}{\nano\meter}. The electron and cation masses are 5.486.10$^{-4}$ a.m.u. and 6.941 a.m.u., respectively. We have simulated 1000 trajectories for each electron energy and molar concentration. The simulations are performed using OpenMM~\cite{Eastman2017}. 

Each trajectory is analyzed to calculate the distances (R) between the water molecules and the cation at time t which are then used to determine the  ICEC cross section \(\sigma_{ICEC}\) according to~\cite{Senk24}:
\begin{align}
	\sigma_{ICEC} = \frac{32 \pi}{E_i^{3/2} E_f^{1/2}} \frac{1}{R^2} \frac{a_\mathrm{A}^3 a_\mathrm{D}^3}{(a_\mathrm{A}^2+a_\mathrm{D}^2)^3} e^{-\frac{R^2}{a_\mathrm{A}^2+a_\mathrm{D}^2}} \sum_{l=0}^\infty (2l+1) J_l
	\label{eq:model}
\end{align}
where $E_i$ and $E_f$ are the incoming and outgoing (also called ICEC) electron energy, respectively. The incoming electron energy is the kinetic energy of the electron obtained at time t in our simulations. The parameters $a_A$ and $a_D$ correspond to the widths of the Gaussians used to approximate the lithium and water orbitals. Following~\cite{Senk24}, their values are set to 211.9 pm and 130.4 pm, respectively.

As in~\cite{Senk24}, we assume an exponential decrease of $J_l$
\begin{align}
	J_l = C e^{-\frac{l(l+1)}{K^2_\mathrm{AV}}}
	\label{eq:J_l_approx}
\end{align}
with
\begin{align}
	K_\mathrm{AV}^2 = (a_\mathrm{A}+R)^2 E_i + (a_\mathrm{D}+R)^2 E_f.
	\label{eq:KAV2}
\end{align}
The value of C depends on the electron affinity of lithium cation and the ionization energy of water: it is 0.279 in this system.

The probability that ICEC takes place at time t is (see~\cite{SisouratPCCP2026} for more details):
\begin{equation}
P_{\text{ICEC}}(t) = 1 - e^{-\sigma_{ICEC} n v \Delta t},
\end{equation}
where $n$ is the cation density ($n=C_m.$N$_\text{A}$ with $C_m$ the cation molar concentration and N$_\text{A}$ the Avogadro number), $v$ is the electron velocity and $\Delta t$ the simulation timestep. In this model, the probability depends only on the average distance between the electron and the cation via $n$. The rationale for this choice is twofold: (i) it avoids introducing any additional free parameter (a capture radius or a distance-dependent interaction) for which no ab initio data is available in the present context; and (ii) the ICEC cross section itself, computed for an isolated electron–cation pair, already encodes the microscopic capture mechanism, so that rescaling it by a local-distance model would lead to double counting the interaction. At each timestep the probability is compared to a pseudo-random number between 0 and 1 sampled from a uniform distribution. If the probability is larger than the pseudo-random number, then we assume one ICEC event takes place. In that case, the incoming electron is removed from the simulation and a new electron with a kinetic energy $E_f$ is added. 

\section{Results and Discussion}

In our simulations, a LEE is randomly placed within the simulation box with a specified initial kinetic energy. As the LEE propagates through the aqueous environment, it undergoes inelastic scattering with the solvent, resulting in continuous energy loss. Inelastic scattering is modeled through the damping force introduced in the previous section. This force implicitly accounts for electronic excitation and ionization of water molecules upon electron impact. These processes affect ICEC in two ways: they modify the electron's kinetic energy, and thereby the ICEC cross section, and they compete with ICEC by slowing the electron down below its threshold energy. Additionally, ICEC may occur: the LEE is captured by the cation and the excess energy is transferred to an adjacent water molecule, leading to its ionization. The energy difference for this process is given by:
\begin{equation}
	\Delta E = EA_{Li^+} - IP_{H_2O} \approx - 6.6 \text{ eV},
\end{equation}
where $EA_{Li^+}$ is the electron affinity of the lithium cation and $IP_{H_2O}$ is the ionization potential of water. The ejected secondary electron, produced with reduced kinetic energy, may itself scatter further and potentially undergo additional ICEC events if its energy remains sufficient.

From the simulations, we extract the probability $P(k)$ that an electron undergoes $k$ ICEC events during its trajectory. Given the time-dependent nature of the ICEC probability—arising from the evolving energy of the electron and the dynamic local environment of the cation—this distribution does not conform to a standard Poisson process. Instead, we model it using a generalized Poisson distribution:
\begin{equation}
	f(k) = \frac{\lambda (\lambda + \alpha k)^{k - 1} e^{-\lambda - \alpha k}}{k!},
\end{equation}
where $\lambda$ represents the baseline rate parameter, and $\alpha$ accounts for the time dependence of the ICEC probability. In this study, we observe that $\alpha \leq 0$, corresponding to an underdispersed distribution. This indicates that the time interval between consecutive ICEC events decreases as more events occur.

\begin{figure}
	\centering
	\includegraphics[width=0.7\linewidth]{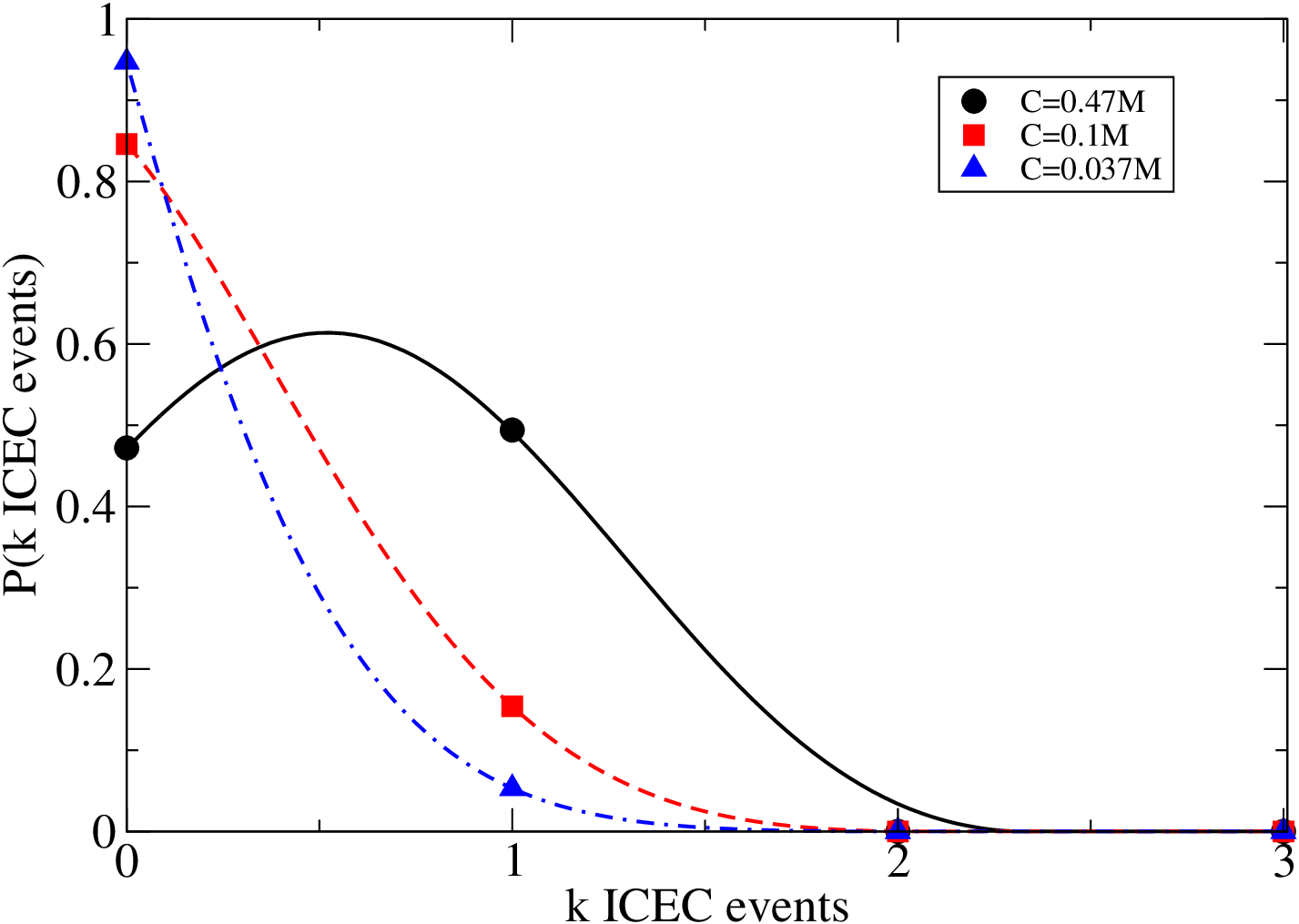}\\
	\includegraphics[width=0.7\linewidth]{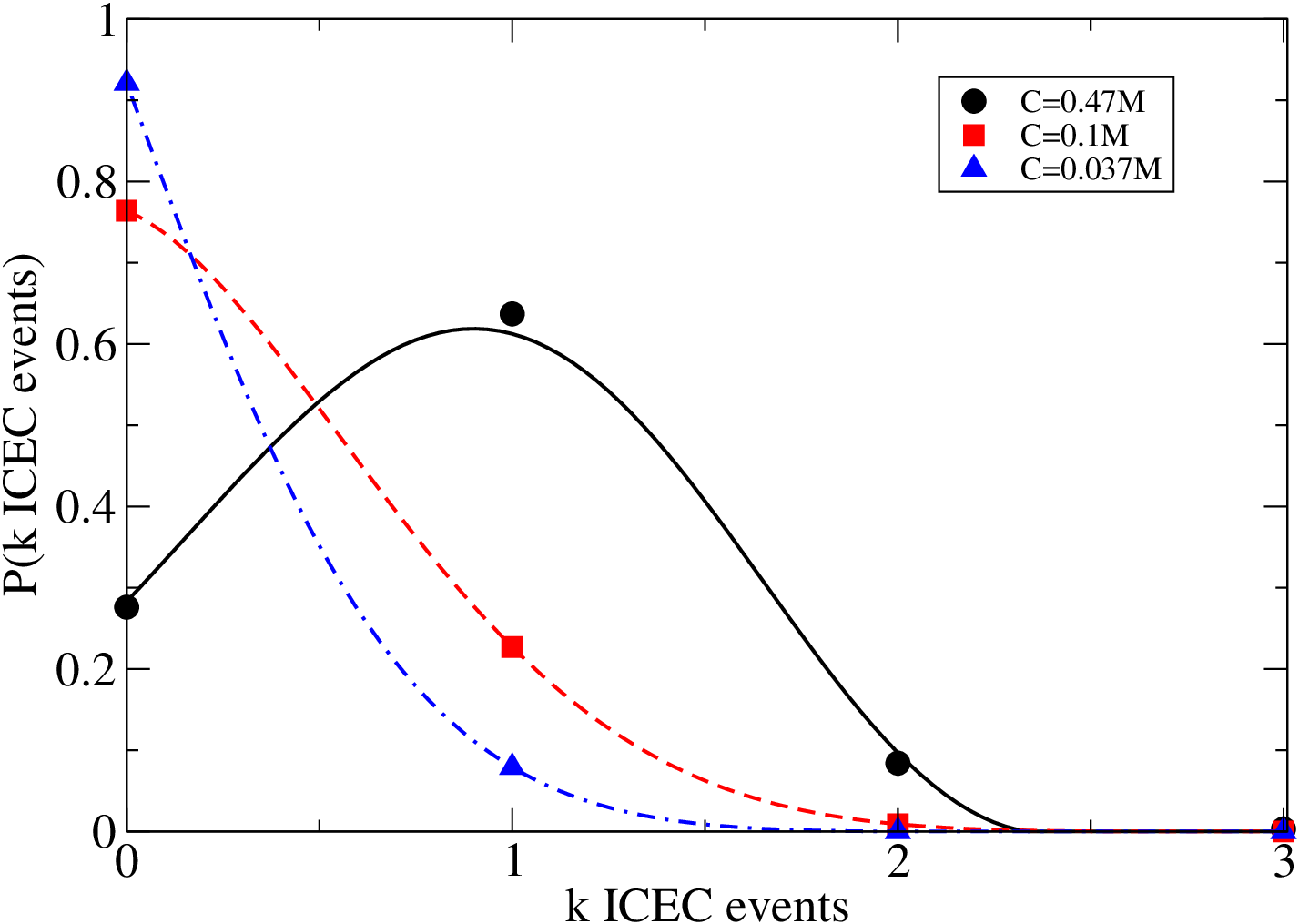}
	\caption{\label{fig:poisson} Probability distribution of k ICEC events (dots) for an electron with 10 eV (top) and 100 eV (bottom) of initial kinetic energy. These distributions were fitted using a generalized Poisson distribution (see text).}
\end{figure}

The ICEC probability distributions are presented in Fig.~\ref{fig:poisson} for electrons with initial kinetic energy of 10 eV and 100 eV. We examine three molar concentrations of the cation: $C_m \approx 0.037$ M, $0.1$ M, and $0.47$ M, corresponding to simulation box sizes of $3.5^3$ nm$^3$, $2.5^3$ nm$^3$, and $1.5^3$ nm$^3$, respectively. The fitted generalized Poisson distributions are overlaid on the data, with the fitted parameters summarized in Table~\ref{tab:poisson_par}.

The results reveal that the data are well-described by an underdispersed Poisson distribution, confirming that the time between successive ICEC events shortens as the number of events increases. Note that for the electron energy of 10 eV, only one ICEC event is energetically possible. In general, at the highest molar concentration ($C_m = 0.47$ M), the probability of one or more ICEC events dominates the distribution.  At lower concentrations, the ICEC probability diminishes, and the distribution approaches a standard Poisson form ($\alpha \approx 0$). For a fixed concentration, higher initial electron energies result in larger $\lambda$ values, indicating a greater likelihood of ICEC events.

It is instructive to compare the number of water molecules ionized via ICEC with that resulting from direct impact ionization. In our simulations, direct ionization is accounted for only implicitly, through the damping force. Nevertheless, an upper bound on the number of water molecules ionized by the direct electron can be estimated from the electron's kinetic energy and the ionization potential of water ($\approx$ 11.33 eV~\cite{Signorell22}). For an electron with 10 eV of kinetic energy, direct ionization is energetically forbidden. Down to about 10-20 eV, ionization remains the dominant contributor to the stopping power of electrons in liquid water. At 100 eV of kinetic energy, an electron can thus ionize at most about 6-7 water molecules.

\begin{table}[h]
	\caption{Fitted parameters of the generalized Poisson distribution \label{tab:poisson_par}. The quality of the fit is evaluated using a pseudo-R$^2$ value (given in the last column): \\ $R^2 = 1 - {\sum(P(k)-P_{fit})^2 / \sum (P(k)-\mathbb{E}[P])^2} $.} 
	\centering{}%
	\begin{tabular}{|c|c|c|c|}
		\hline 
		 & $\lambda$ & $\alpha$ & $R^2$ \\
		\hline	
		10eV/0.037M & 0.057 & -0.027 & 0.95\\	
		10eV/0.1M & 0.167 & -0.084 & 1.00\\	
		10eV/0.47M & 0.753 & -0.327 & 0.99\\	
		\hline 
		100eV/0.037M & 0.082 & -0.041 & 0.92\\	
		100eV/0.1M & 0.269 & -0.099 & 1.00\\	
		100eV/0.47M & 1.263 & -0.539 & 0.98\\	
		\hline 
	\end{tabular}
\end{table}

The results presented thus far demonstrate that low-energy electrons can efficiently lose energy through ICEC. To quantify the efficiency and timescale of this energy loss process, we have analyzed the electron energy distributions as a function of time extracted from the simulations, for the lowest and highest cation concentrations.

\begin{figure}
	\centering
	\includegraphics[width=0.6\linewidth]{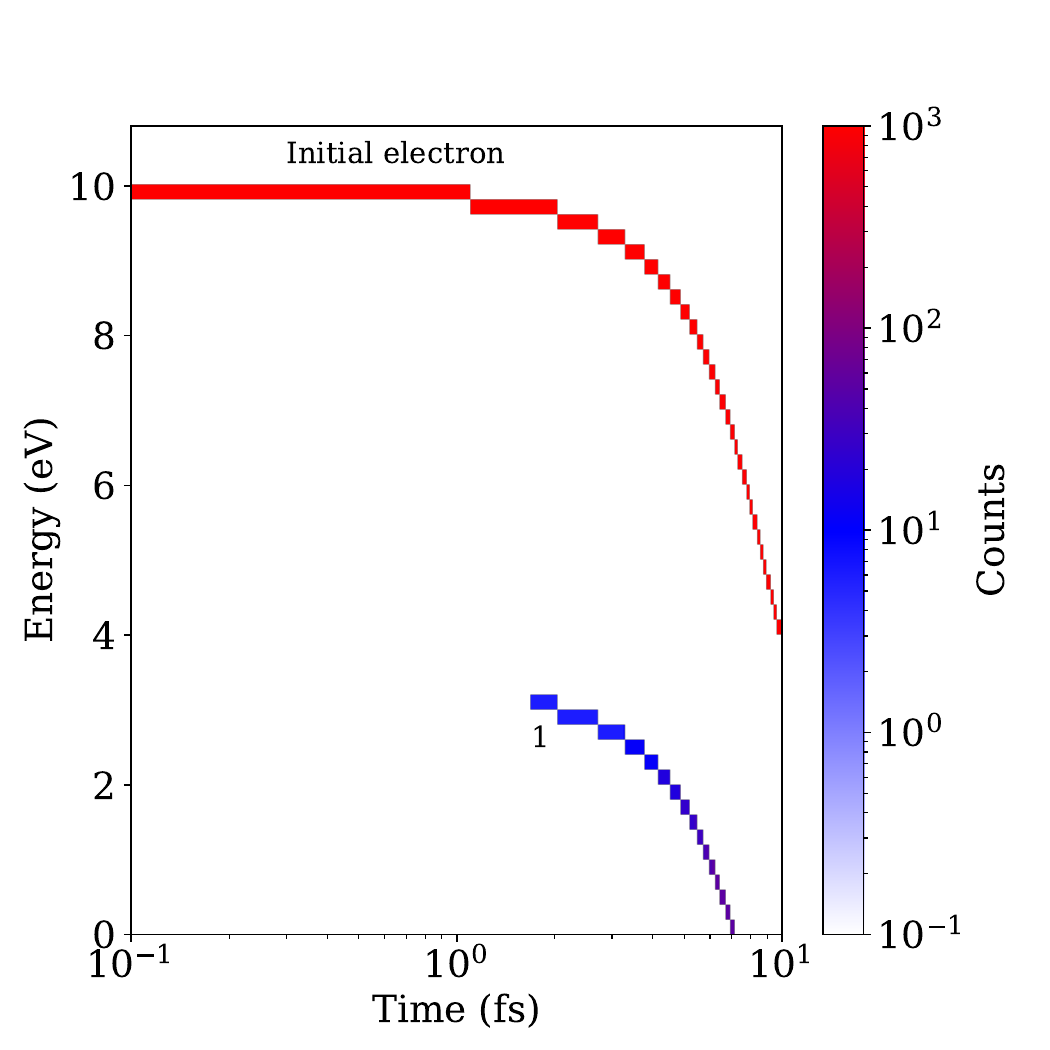}
	\includegraphics[width=0.6\linewidth]{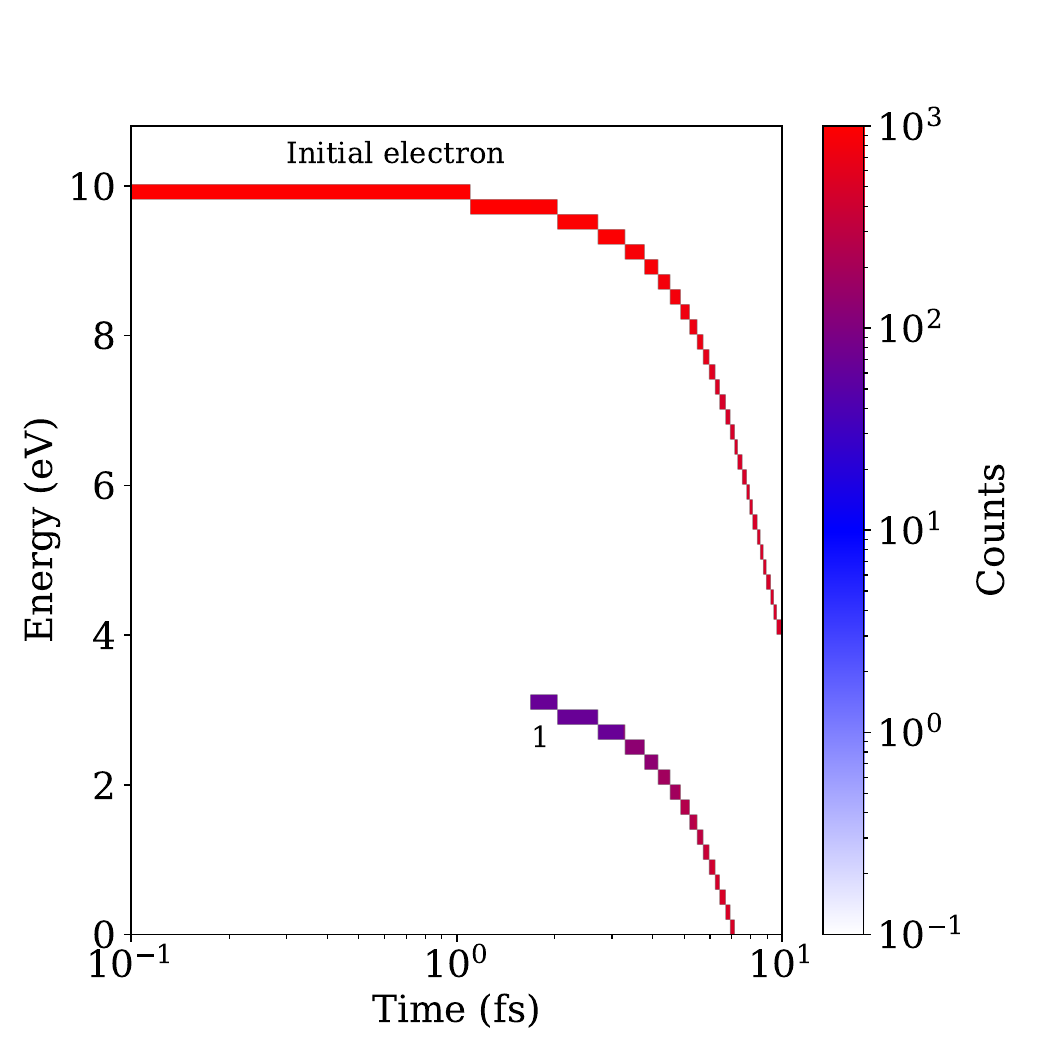}
	\caption{\label{fig:kin10ev} Electron energy distribution as function of time for $C_m$=0.037~M (top) and  $C_m$=0.47~M (bottom) and an initial kinetic energy electron of 10 eV. The upper band in each plot corresponds to the kinetic energy of the initial electron (no ICEC event). The lower band represents the kinetic energy of the ICEC electron after one event.}
\end{figure}

\begin{figure}
	\centering
	\includegraphics[width=0.6\linewidth]{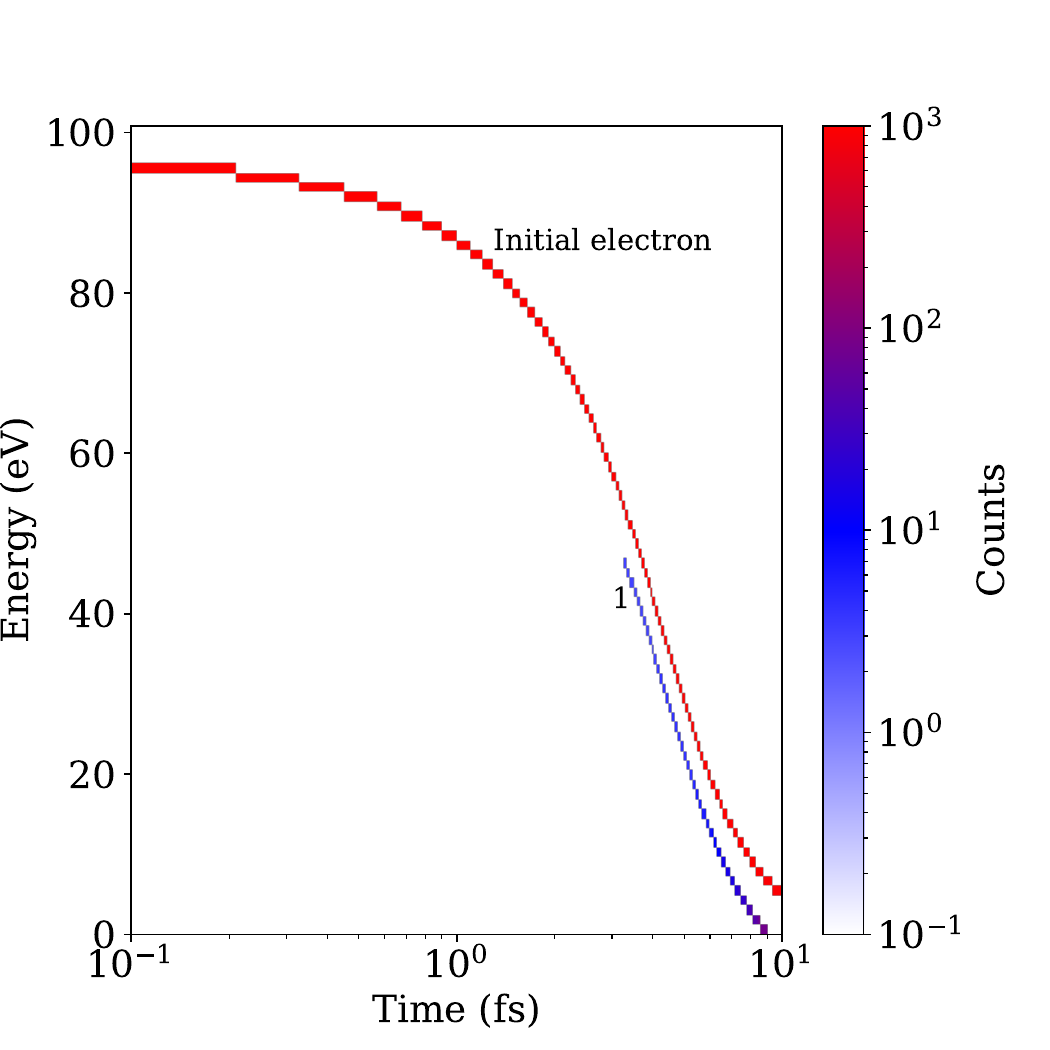}
	\includegraphics[width=0.6\linewidth]{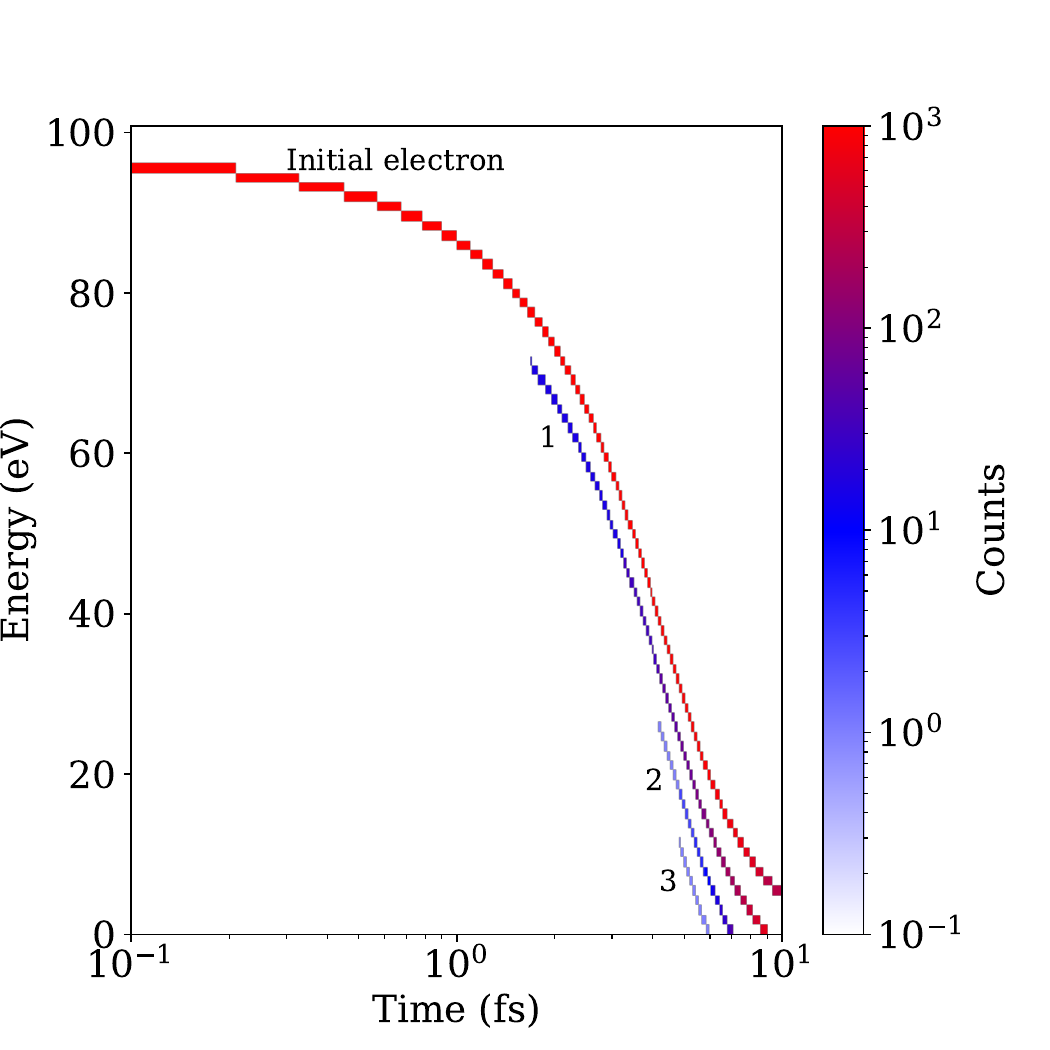}
	\caption{\label{fig:kin100ev} Electron energy distribution as function of time for $C_m$=0.037~M (top) and  $C_m$=0.47~M  (bottom) and an initial kinetic energy electron of 100 eV. The upper band in each plot corresponds to the kinetic energy of the initial electron (no ICEC event).  The lower bands represent the kinetic energy of the ICEC electron after a number of events which is given below each band.}
\end{figure}

Fig.~\ref{fig:kin10ev} illustrates the time-dependent energy distributions for an electron with an initial kinetic energy of 10 eV and a cation concentration of $C_m = 0.037$ M and $C_m = 0.47$ M. Similarly, Fig.~\ref{fig:kin100ev} shows the corresponding distributions for an electron with an initial kinetic energy of 100 eV under the same concentration conditions. These figures provide insight into how rapidly and effectively LEEs lose energy via ICEC, depending on both their initial energy and the local cation environment.

The energy distributions for electrons with initial kinetic energies of 10 eV at both molar concentrations, as well as for 100 eV at the lowest concentration, exhibit two distinct \textit{bands}. The upper band corresponds to electrons that did not undergo ICEC. It is worth noting that, for a 10 eV electron, ICEC becomes energetically inaccessible after 4--5 fs, while for a 100~eV electron, this occurs after 7--8 fs. The lower band represents electrons that have undergone one ICEC event. Futhermore, electrons undergoing ICEC reach near-zero energy significantly faster, which is a critical observation, as electrons that lose sufficient energy can subsequently become solvated. Note that the solvation stage itself is not addressed in this work~\footnote{We direct the reader to a recent study~\cite{Okpara2026} and references therein for the simulation of solvated electrons.}. At higher cation concentrations, as shown in the lower panel of Fig.~\ref{fig:kin100ev}, 100~eV electrons undergoing multiple ICEC events lose their energy much more rapidly, with electrons experiencing three ICEC events reaching near-zero energy in approximately 5 fs.

The localization of low-energy electrons is also a key aspect, where ICEC can play a significant role. From our simulations, we can directly extract the distance traveled by the electron before undergoing an ICEC event. The mean and standard deviation of this distribution, for the different concentrations and the two initial kinetic energies considered in this work, are shown in Fig.~\ref{fig:eloc}. These distances are on average in the range of 20-50 \AA{}. It is instructive to compare these distances to the size of a radiation spur, i.e., the characteristic region in which the energy of an ionizing radiation track is deposited. According to the Samuel--Magee model~\cite{Mozumder}, the mean radius of an initial radiation spur in water is smaller than 10 \AA. Our model thus suggests that ICEC reactions occur predominantly outside the initial radiation spur.

Furthermore, since the excess energy of the captured electron is preferentially transferred to a solvent molecule within the first hydration shell~\cite{Molle23}, it is expected that electrons with near-zero kinetic energy accumulate in the vicinity of the cations. While a rigorous theoretical description of such localized electrons would require a quantum mechanical approach (see, e.g.,~\cite{Okpara2026} and references therein), we can estimate an upper limit for the distance between the cation and the ICEC electron at the point where the latter reaches zero kinetic energy. This upper limit is defined as the sum of the distance between the cation and the ionized water molecule and the maximum distance the ICEC electron can travel, which we approximate as the ratio of the electron's residual energy to the electronic stopping power. The mean and standard deviation of this distribution are shown in Fig.~\ref{fig:eloc} as well. Our results indicate that, {for all concentrations and both electron energies, most ICEC electrons come to rest within a distance of 0.3-0.4 nm, which is smaller than the radius of the second hydration shell. This suggests a significant accumulation of solvated electrons in the immediate vicinity of the cations. 

\begin{figure}
	\centering
	\includegraphics[width=0.7\linewidth]{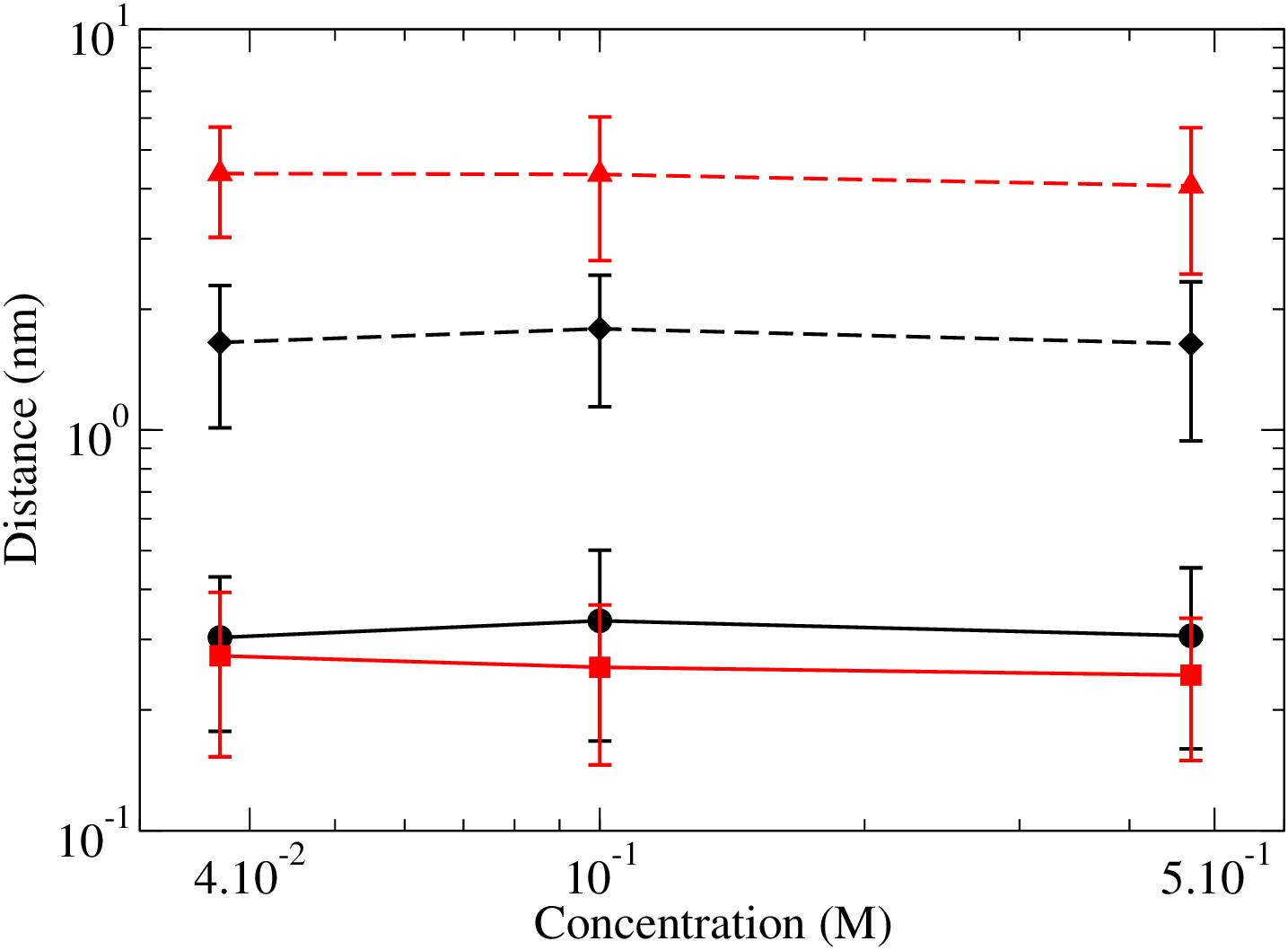}
	\caption{\label{fig:eloc} Full lines: Mean distance between the cation and the ICEC electron when the latter reaches zero kinetic energy (see text) as function of the cation concentration for two initial electron kinetic energy (black dots: 10 eV, red squares: 100 eV). Dashed lines: Mean distance traveled by the electron before undergoing an ICEC event as function of the cation concentration for two initial electron kinetic energy (black diamonds: 10 eV, red triangles: 100 eV). The error bars correspond to the standard deviation of the distributions}
\end{figure}

\section{Conclusions}

In this work, we have investigated the role of Interatomic Coulombic Electron Capture (ICEC) as a mechanism for energy loss and transport of low-energy electrons in aqueous solutions containing cations. Our molecular dynamics simulations reveal that ICEC is an efficient pathway for rapid deceleration of LEEs, with the energy loss dynamics strongly dependent on both the initial kinetic energy of the electron and the cation concentration.

Electrons undergoing ICEC reach near-zero energy significantly faster, a critical factor for their subsequent solvation. At higher cation concentrations, multiple ICEC events can occur in rapid succession, leading to near-instantaneous energy dissipation. Furthermore, our analysis of the generalized Poisson distribution of ICEC events underscores the time-dependent nature of the process, with underdispersed distributions indicating that the time between two ICEC events decreases as more events take place.

Beyond energy loss, ICEC may also play a key role in the spatial localization of LEEs. The preferential transfer of excess energy to solvent molecules within the first hydration shell suggests that near-zero eV electrons tend to accumulate in the vicinity of cations. This localization has important implications for the spatial distribution of reactive species in irradiated aqueous systems, which govern subsequent chemical and biological reactions.

\section{Acknowledgments}
N.S. and J.S acknowledge the Agence Nationale de la Recherche (ANR) and the Deutsche Forschungsgemeinschaft (DFG) for their financial support through the QD4ICEC project (Grant No. ANR-22-CE92-0071-01). N.S. also expresses gratitude to the Indo-French Centre for the Promotion of Advanced Research (CEFIPRA) for funding under Project 6704-2. Additionally, N.S. thanks Prof. Lorenz Cederbaum for insightful and fruitful discussions. A.L.G.M. and N.S. acknowledge the support of PLAS@PAR: Plasma Physics Research Federation in Paris.

\section{References}
\bibliographystyle{apsrev4-1}   
\bibliography{refs.bib}

@article{gokhberg_interatomic_2010,
    title = {Interatomic {Coulombic} Electron Capture},
    volume = {82},
    number = {5},
    urldate = {2023-09-19},
    journal = {Phys. Rev. A},
    author = {Gokhberg, K. and Cederbaum, L. S.},
    month = nov,
    year = {2010},
    pages = {052707},
}

@article{gokhberg_environment_2009,
    title = {Environment Assisted Electron Capture},
    volume = {42},
    number = {23},
    urldate = {2023-09-28},
    journal = {J. Phys. B},
    author = {Gokhberg, Kirill and Cederbaum, Lorenz S.},
    month = nov,
    year = {2009},
    pages = {231001},
}

@article{bande_interatomic_2023,
    title = {Interatomic {Coulombic} Electron Capture: The Story So Far},
    volume = {56},
    number = {23},
    urldate = {2024-01-10},
    journal = {J. Phys. B},
    author = {Bande, Annika and Fasshauer, Elke and Molle, Axel and Peláez, Daniel and Pont, Federico M. and Sisourat, Nicolas},
    month = nov,
    year = {2023},
    pages = {232001},
}

@article{Jorgensen83,
    author = {Jorgensen, William L. and Chandrasekhar, Jayaraman and Madura, Jeffry D. and Impey, Roger W. and Klein, Michael L.},
    title = {Comparison of Simple Potential Functions for Simulating Liquid Water},
    journal = {J. Chem. Phys.},
    volume = {79},
    number = {2},
    pages = {926-935},
    year = {1983},
    month = {07},
}

@article{Case2005,
    author = {Case, David A. and Cheatham III, Thomas E. and Darden, Tom and Gohlke, Holger and Luo, Ray and Merz Jr., Kenneth M. and Onufriev, Alexey and Simmerling, Carlos and Wang, Bing and Woods, Robert J.},
    title = {The Amber Biomolecular Simulation Programs},
    journal = {J. Comput. Chem.},
    volume = {26},
    number = {16},
    pages = {1668-1688},
    year = {2005}
}

@article{Eastman2017,
    author = {Eastman, Peter and Swails, Jason and Chodera, John D. and McGibbon, Robert T. and Zhao, Yutong and Beauchamp, Kyle A. and Wang, Lee-Ping and Simmonett, Andrew C. and Harrigan, Matthew P. and Stern, Chaya D. and Wiewiora, Rafal P. and Brooks, Bernard R. and Pande, Vijay S.},
    journal = {PLOS Computational Biology},
    publisher = {Public Library of Science},
    title = {OpenMM 7: Rapid Development of High Performance Algorithms for Molecular Dynamics},
    year = {2017},
    month = {07},
    volume = {13},
    pages = {1-17},
}

@article{Castillo21,
    title = {Stopping Power and CSDA Range of Electrons in Liquid Water, LiF, CaF2, and Al2O3 from the Energy Gap up to 433 keV},
    journal = {Nuclear Instruments and Methods in Physics Research Section B: Beam Interactions with Materials and Atoms},
    volume = {502},
    pages = {189-197},
    year = {2021},
    author = {L.R. Castillo-Rico and M.A. Flores-Mancera and G. Massillon-JL},
}

@article{Senk24,
    author = {Šenk, Jan and Graves, Vincent and Gorfinkiel, Jimena D. and Kolorenč, Přemysl and Sisourat, Nicolas},
    title = {Interatomic Coulombic Electron Capture Beyond the Virtual Photon Approximation},
    journal = {J. Chem. Phys.},
    volume = {161},
    number = {17},
    pages = {174113},
    year = {2024},
    month = {11},
}

@article{Sisourat18,
    title = {Interatomic Coulombic Electron Capture from First Principles},
    author = {Sisourat, Nicolas and Miteva, Tsveta and Gorfinkiel, Jimena D. and Gokhberg, Kirill and Cederbaum, Lorenz S.},
    journal = {Phys. Rev. A},
    volume = {98},
    issue = {2},
    pages = {020701},
    numpages = {4},
    year = {2018},
}

@article{Graves24,
    author = {Graves, Vincent and Šenk, Jan and Kolorenč, Přemysl and Sisourat, Nicolas and Gorfinkiel, Jimena D.},
    title = {Virtual Photon Exchange vs Electron Transfer in Interparticle Coulombic Electron Capture},
    journal = {J. Chem. Phys.},
    volume = {160},
    number = {20},
    pages = {204306},
    year = {2024},
}

@article{Pont13,
    title = {Controlled Energy-Selected Electron Capture and Release in Double Quantum Dots},
    author = {Pont, Federico M. and Bande, Annika and Cederbaum, Lorenz S.},
    journal = {Phys. Rev. B},
    volume = {88},
    issue = {24},
    pages = {241304},
    numpages = {5},
    year = {2013},
}

@article{Pont16,
    year = {2016},
    month = {jan},
    publisher = {IOP Publishing},
    volume = {28},
    number = {7},
    pages = {075301},
    author = {Pont, Federico M and Bande, Annika and Cederbaum, Lorenz S},
    title = {Electron-Correlation Driven Capture and Release in Double Quantum Dots},
    journal = {Journal of Physics: Condensed Matter},
}

@article{Molle23,
    author = {Molle, Axel and Zatsarinny, Oleg and Jagau, Thomas and Dubois, Alain and Sisourat, Nicolas},
    title = {Water-Assisted Electron Capture Exceeds Photorecombination in Biological Conditions},
    journal = {J. Chem. Phys.},
    volume = {158},
    number = {13},
    pages = {134306},
    year = {2023},
    month = {04},
}

@article{Jahr25,
    author = {Jahr, Elena M. and Šenk, Jan and Drennhaus, Jan P. and Kolorenč, Přemysl and Sisourat, Nicolas and Fasshauer, Elke},
    title = {Influence of Vibrational Motion and Temperature on Interatomic Coulombic Electron Capture},
    journal = {J. Chem. Phys.},
    volume = {163},
    number = {8},
    pages = {084313},
    year = {2025},
    month = {08},
}

@article{Lee2026,
    author = {Lee, Hoon and Bartels, David M. and McClarren, Ryan G.},
    title = {Electron Transport (0.2 eV–10 keV) in Liquid Water: Resolving Discrepancies Between Track Simulations and Radiolysis Data},
    journal = {RSC Advances},
    volume = {16},
    number = {22},
    pages = {20065-20086},
    year = {2026},
    month = {04},
}

@article{Signorell2020,
    title = {Electron Scattering in Liquid Water and Amorphous Ice: A Striking Resemblance},
    author = {Signorell, Ruth},
    journal = {Phys. Rev. Lett.},
    volume = {124},
    issue = {20},
    pages = {205501},
    numpages = {5},
    year = {2020},
    month = {May},
    publisher = {American Physical Society},
}

@article{Mama18,
    author = {Mamatkulov, Shavkat and Schwierz, Nadine},
    title = {Force Fields for Monovalent and Divalent Metal Cations in TIP3P Water Based on Thermodynamic and Kinetic Properties},
    journal = {The Journal of Chemical Physics},
    volume = {148},
    number = {7},
    pages = {074504},
    year = {2018},
    month = {02},
}

@article{Okpara2026,
    author = {Okpara, Nathaniel and Goullieux, Mathilde and Inhester, Ludger and Santra, Robin},
    title = {Impact of Initial Electron Localization on Electron Solvation Dynamics in Liquid Water},
    journal = {The Journal of Physical Chemistry Letters},
    year = {2026},
    month = {06},
}

@article{SisouratPCCP2026,
    author = {Sisourat, Nicolas},
    title = {Semiclassical Description of Intermolecular Coulombic Electron Capture in Solutions},
    journal = {Physical Chemistry Chemical Physics},
    year = {2026},
    month = {07},
}

@article{Zoro2019,
    author = {Maria Antonietta Zoroddu and Jan Aaseth and Guido Crisponi and Serenella Medici and Massimiliano Peana and Valeria Marina Nurchi},
    title = {The Essential Metals for Humans: A Brief Overview},
    journal = {Journal of Inorganic Biochemistry},
    volume = {195},
    pages = {120-129},
    year = {2019},
}

@article{Mozumder69,
    author = {Mozumder, A.},
    title = {Neutralization of Isolated Ion Pair in Polar Media. I. Theory for the Yield of Solvated Electrons},
    journal = {The Journal of Chemical Physics},
    volume = {50},
    number = {8},
    pages = {3153-3161},
    year = {1969},
    month = {04},
}

@article{Schwarz69,
    author = {Schwarz, Harold A.},
    title = {Applications of the Spur Diffusion Model to the Radiation Chemistry of Aqueous Solutions},
    journal = {The Journal of Physical Chemistry},
    year = {1969},
    month = {Jun},
    day = {01},
    publisher = {American Chemical Society},
    volume = {73},
    number = {6},
    pages = {1928-1937},
}

@article{Alizadeh15,
    author = {Alizadeh, Elahe and Orlando, Thomas M. and Sanche, Léon},
    title = {Biomolecular Damage Induced by Ionizing Radiation: The Direct and Indirect Effects of Low-Energy Electrons on DNA},
    journal = {Annual Review of Physical Chemistry},
    volume = {66},
    number = {Volume 66, 2015},
    pages = {379-398},
    year = {2015},
}

@article{Abel13,
    author = {Abel, Bernd},
    title = {Hydrated Interfacial Ions and Electrons},
    journal = {Annual Review of Physical Chemistry},
    volume = {64},
    number = {Volume 64, 2013},
    pages = {533-552},
    publisher = {Annual Reviews},
    year = {2013},
}

@article{Nikjoo2016,
    year = {2016},
    month = {sep},
    publisher = {IOP Publishing},
    volume = {79},
    number = {11},
    pages = {116601},
    author = {Nikjoo, H and Emfietzoglou, D and Liamsuwan, T and Taleei, R and Liljequist, D and Uehara, S},
    title = {Radiation Track, DNA Damage and Response—A Review},
    journal = {Reports on Progress in Physics},
}

@incollection{Mozumder,
title = {Chapter 7 - Spur Theory of Radiation Chemical Yields: Diffusion and Stochastic Models},
booktitle = {Fundamentals of Radiation Chemistry},
publisher = {Academic Press},
address = {San Diego},
pages = {199-245},
year = {1999},
isbn = {978-0-12-509390-3},
author = {A. Mozumder},
}

@article{Schnitker87,
    author = {Schnitker, J\"urgen and Rossky, Peter J.},
    title = {An electron-water pseudopotential for condensed phase simulation},
    journal = {J. Chem. Phys.},
    volume = {86},
    number = {6},
    pages = {3462-3470},
    year = {1987},
    month = {03},
}

@article{Incerti19,
    author = {Incerti, S. and Kyriakou, I. and Bordage, M. C. and Guatelli, S. and Ivanchenko, V. and Emfietzoglou, D.},
    title = {Track structure simulations of proximity functions in liquid water using the Geant4-DNA toolkit},
    journal = {Journal of Applied Physics},
    volume = {125},
    number = {10},
    pages = {104301},
    year = {2019},
    month = {03},
}

@article{Signorell22,
    author = {Signorell, Ruth and Winter, Bernd},
    title = {Photoionization of the aqueous phase: clusters, droplets and liquid jets},
    journal = {Physical Chemistry Chemical Physics},
    volume = {24},
    number = {22},
    pages = {13438-13460},
    year = {2022},
    month = {06},
}

\end{document}